\documentclass[aps,prl,reprint,amsmath,amssymb,nofootinbib]{revtex4-2}
\usepackage{cmap}
\usepackage{graphicx}
\usepackage{bm}
\usepackage[hidelinks]{hyperref}
\begin{document}
\title{Persistent failure of learned Hamiltonian surrogates at Krein resonances}
\author{Qing Luo}
\email{luoqing@ustc.edu.cn}
\affiliation{School of Nuclear Science and Technology, University of Science and Technology of China, Hefei 230029, China}
\affiliation{National Synchrotron Radiation Laboratory, University of Science and Technology of China, Hefei 230029, China}
\begin{abstract}
Near a semisimple sum resonance, learned symplectic maps can falsely predict spectral instability. Isotropic Gaussian errors of scale $\sigma_\varphi$ give $P(\delta)\simeq e^{-\pi^2\delta^2/(2\sigma_\varphi^2)}/\sqrt{2}$ at detuning $\delta$. More data narrow the band, not the peak; isolated difference lines stay protected. Time-reversible separable models and shallow networks can miss one coupling quadrature. For a 100:1 flat beam, a Fisher fit on $\mathrm{Sp}(4)$ predicts a peak of 0.194 and higher detection power than matched shrinkage. CERN SPS data test the error model off resonance.
\end{abstract}
\maketitle
\section{Introduction}

Learned models of Hamiltonian systems, from Hamiltonian neural networks to physics-based surrogates
\cite{Greydanus2019HNN,Ivanov2020NNBeamDynamics}, are increasingly used for long-horizon prediction. Long-term trajectory accuracy \cite{Chen2021ExactlySymplectic} and general limits on spectral learning \cite{Colbrook2026Adversarial} leave open a local question about stability. One-step accuracy can hide a spectral collision in a learned symplectic map:
multipliers can drift along the unit circle, and away from $\pm1$ they must collide to leave it. At an
isolated semisimple (diagonalizable) sum resonance the collision is already present in the stable map. How
often does learning split the multipliers off the circle?

Classical Krein theory identifies destabilizing perturbations \cite{Howard1987LinearStability,Chung2020KreinBand}. We fit a linear one-period map in $\mathrm{Sp}(4)$ to noisy data \cite{Tsiamis2023FiniteSample}. In a storage ring this is the one-turn map, with uncoupled tunes $\nu_x,\nu_y$ corresponding to phase advances $2\pi\nu_x,2\pi\nu_y$ per turn. Near the sum resonance $\nu_x+\nu_y=1$, three error components govern the leading radial splitting: errors in the two coupling quadratures open a spurious unstable band, while a detuning error shifts its center. At exact resonance, the fitted map is unstable to leading order when the half-width exceeds the magnitude of this shift. For isotropic errors, the instability probability is the fraction of solid angle occupied by unstable directions. Integrating over the three Gaussian errors at detuning $\delta=\nu_x+\nu_y-1$ gives Eq.~\eqref{eq:1}, $P(\delta)=2^{-1/2}\exp[-\pi^2\delta^2/(2\sigma_\varphi^2)]$ with $\sigma_\varphi=\sigma/(\sqrt{2n}r_0)$.

Several modeling choices act on the same cone. To leading order in $\sigma/r_0$, more data and longer rollouts shrink errors without changing their angular distribution (SM, Sec.~S2.5) \cite{Supplemental}. Architectural restrictions can suppress one coupling quadrature, and a Frobenius map penalty attenuates both. Nonlinear sampling can shift the peak by a statistical linewidth. For flat beams, unweighted projection can discard coupling information.

The sum and half-integer resonances allow instability. At an isolated difference resonance the two modes have the same Krein signature and remain stable under sufficiently small symplectic perturbations \cite{Howard1987LinearStability,Chung2020KreinBand}. Low-emittance rings use this resonance to share emittance between planes \cite{Li2022RoundBeam}. Inverting Eq.~\eqref{eq:1} gives the detuning required for a prescribed false-alarm probability. For a flat beam, a Fisher fit on $\mathrm{Sp}(4)$ exploits the anisotropy of the sampled phase space. Weak damping in both planes opens the cone into a one-sheeted hyperboloid \cite{Kirillov2010WhitneyUmbrella}.

At perturbation amplitude $\varepsilon=10^{-3}$, the cone criterion and the full $\mathrm{Sp}(4)$ spectrum give the same stability verdict in all $2\times10^4$ trials (SM, Sec.~S1.2). We test the law on the lattice of the Hefei Advanced Light Facility (HALF) and on a nonlinear counter-rotating 4D Froeschl\'e-type map \cite{Froeschle1972FourDimensional}. Krein collisions and period-doubling bifurcations occur in systems ranging from plasmas and rotating machinery to celestial mechanics. With precisely adjustable tunes and turn-by-turn diagnostics, storage rings offer a natural test bed for both learned Hamiltonian models and theories of their reliability. Using archival CERN Super Proton Synchrotron (SPS) measurements \cite{Bartosik2024SPS}, we test the isotropic error model on 60 windows of a single off-resonance record. Nonlinear resonances can limit dynamic aperture even under linear spectral stability.

\section{Theory: the margin from a Krein collision}

\subsection{Symplectic stability constraints}

Let $M\in\mathrm{Sp}(2d,\mathbb R)$ be a one-turn map with a fixed point. Its eigenvalues come in reciprocal
pairs. Away from $\pm1$ a conjugate pair can leave the unit circle only by colliding with another pair of opposite
Krein signature \cite{Kuwamura2006KreinFormula,Kapitula2004KreinCounting}; at the half-integer line
$2\nu_x=1$ the pair itself meets at $-1$ and splits there. 
For the linear map $M=[R(2\pi\nu_x)\oplus R(2\pi\nu_y)]\,K_{\rm skew}(k_s)$ the collision is explicit.
Across the sum line $\nu_x+\nu_y=1$ the unstable band has half-width

\begin{equation*}
\Delta\nu_c=\frac{|k_s|}{2\pi}+O(k_s^3).
\end{equation*}

Under a generic symplectic perturbation, unstable bands sit on the sum and half-integer lines while the difference line is protected for sufficiently small perturbations (numerically elliptic to machine precision; SM).

\subsection{Estimation errors at resonance}

The true map $M_0$ is stable and block diagonal, with no skew. At an isolated semisimple collision of opposite signatures, the leading discriminant defines a cone \cite{MacKay1986Equilibria}. For isotropic errors the false-alarm probability at resonance equals the fraction of solid angle occupied by unstable directions. In $\mathrm{Sp}(6)$ we find $P(0)=0.70\pm0.01$ with generic perturbations coupling to a spectator plane at $\nu_s=0.45$ (SM).
From $n$ samples with independent Gaussian per-coordinate output noise of scale $\sigma$ and a design with $XX^\top/n\to r_0^2 I$, we symplectify the least-squares estimate by a Cayley transform \cite{MacKay2006Healy}. Direct fitting on $\mathrm{Sp}(4)$ is a constrained regression \cite{Baddoo2023PhysicsDMD,Sha2026VectorAlignment}. For the rotations considered here in Courant--Snyder coordinates, the Frobenius projection and the Fisher fit agree to first order for isotropic inputs and generally differ for flat beams (SM, Sec.~S2). The characteristic phase error is

\begin{equation*}
\sigma_\varphi=\frac{\sigma}{\sqrt{2n}\,r_0},
\end{equation*}

with $r_0$ the per-coordinate rms amplitude of the training states. Projecting a random perturbation onto
$\mathfrak{sp}(4)$ and restricting to the degenerate two-dimensional subspace at the sum resonance
leaves three independent Gaussian combinations: a random detuning shift, and two orthogonal coupling
components. In units of $\sqrt2\,\sigma_\varphi$ these components are independent standard normals $z_0,z_1,z_2$. To leading order the pair leaves the unit circle when

\begin{equation*}
\bigl(a+z_0\bigr)^2<z_1^2+z_2^2 ,\qquad a\equiv\frac{\sqrt2\,\pi\delta}{\sigma_\varphi},
\end{equation*}

where $\delta=\nu_x+\nu_y-1$. Since $z_1^2+z_2^2\sim\chi_2^2$, the conditional probability of instability at fixed $z_0$ is $\exp[-(a+z_0)^2/2]$. Averaging over $z_0$ gives

\begin{equation}
P_{\rm sum}(\delta)=\frac{1}{\sqrt2}\exp\!\left(-\frac{\pi^2\delta^2}{2\sigma_\varphi^2}\right).
\label{eq:1}
\end{equation}

\begin{figure*}[t]\centering
\includegraphics[width=0.88\textwidth]{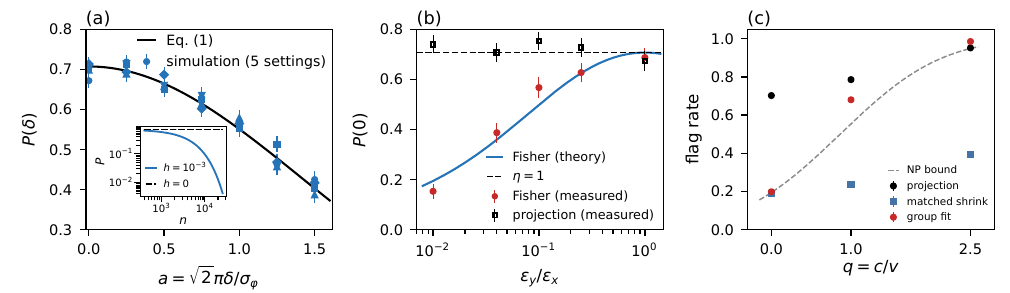}
\caption{The failure law and its ingredients. (a) Measured $P(\delta)$ for five $(n,\sigma/r_0)$ settings $(400,0.10)$, $(1600,0.10)$, $(6400,0.10)$, $(1600,0.05)$, $(1600,0.20)$ (600 estimates per point, binomial error bars) collapses onto Eq.~\eqref{eq:1} as a function of $a=\sqrt{2}\pi\delta/\sigma_\varphi$; the inset shows the predicted $\Pr(\ln\rho>h)$ for $h=10^{-3}$ and $h=0$ at $\sigma/r_0=0.10$. (b) For a flat beam, unweighted projection predicts $1/\sqrt2$ while the Fisher-metric fit on $\mathrm{Sp}(4)$ predicts $0.194$ at $\epsilon_y/\epsilon_x=0.01$; filled circles, Fisher fit (150 repetitions each); open squares, measured projection. (c) Flag rate against the true coupling $q=c/v$ at $100{:}1$ ($v=1.78\times10^{-3}$ is the detuning-error standard deviation): projection (black circles), matched shrinkage (steel-blue squares), group fit (red circles, the Fisher fit of (b)); the dashed line is the projected-data Neyman--Pearson bound at $\alpha=0.194$; the flag rate at $q=0$ is the false-alarm rate ($2\times10^4$ estimates per point).}\label{fig:main}\end{figure*}

Equation~\eqref{eq:1} has no free parameters. The curves collapse against $\delta/\sigma_\varphi$. The peak $1/\sqrt2=\cos(\pi/4)$ is the solid-angle fraction of the equatorial belt between two $\pi/4$ cones. At zero detuning the same inequality selects complex pairs in a two-level Gaussian pseudo-Hermitian model \cite{Xiao2022RealLevels} and real pairs in a $2\times2$ real Gaussian matrix \cite{Edelman1997}. In the joint limit $s=\sigma_\varphi\to0$ with $\delta/s\to t$ and $h/s\to\ell\ge0$, the spectral radius $\rho=\max|\lambda|$ satisfies

\begin{equation*}
\Pr(\ln\rho>h)\to\frac{1}{\sqrt2}\exp\!\left(-\frac{\pi^2t^2}{2}-\ell^2\right),
\end{equation*}

so more data reduce the chance of exceeding $h>0$, while the $h=0$ peak stays at $1/\sqrt2$ [Fig.~\ref{fig:main}(a)].

For each fit the unstable band has half-width $[\sigma_\varphi/(\sqrt2\,\pi)]\sqrt{z_1^2+z_2^2}$. This Rayleigh distribution has median $\sigma_\varphi\sqrt{\ln 2}/\pi=0.2650\,\sigma_\varphi$ and mean $\sigma_\varphi/(2\sqrt\pi)=0.2821\,\sigma_\varphi$.

The same construction on a half-integer line, $2\nu_x=1$, gives the same three-component variance with a $\sqrt2$ larger detuning projection (equivalently, half the variance in phase-angle units), so with $\delta_h=\nu_x-\tfrac12$,

\begin{equation}
P_{\rm half}(\delta_h)=\frac{1}{\sqrt2}\exp\!\left(-\frac{\pi^2\delta_h^2}{\sigma_\varphi^2}\right),
\label{eq:2}
\end{equation}

that is, the same peak and a width smaller by $1/\sqrt2$. Random quadrupole errors produce a distribution of half-integer stopband widths \cite{Dutt1993Stopband}. Here the fit randomizes both the center and the width.

Near the sum resonance, the conditional mean growth rate of unstable fits is $\sqrt{\pi}\,\sigma_\varphi/2$. The time to reach a fixed amplification scales as $n^{1/2}$ (SM, Sec.~S1.8).

The three resonant generators commute with $M_0$ on the sum line. In the rollout loss $\sum_{k=1}^{H}\|M^k y_0-y_k\|^2$, the linear response at step $k$ therefore scales by $k$ in all three directions. Write $S_j=\sum_{k=1}^H k^j$ and let $\sigma_\varphi(1)$ denote the clean-input, one-step scale. The scale becomes $\sigma_\varphi(1)/\sqrt{S_2}$ for clean inputs and $\sigma_\varphi(1)\sqrt{S_1^2+S_2}/S_2$ for equally noisy inputs and outputs. For an isotropic design at fixed $n$, extending the horizon preserves the leading peak $P_H(0)=1/\sqrt2$ in the small-noise limit (SM, Sec.~S2.5).

\subsection{Anisotropy and estimator dependence}

In phase units the local instability criterion reads $R>|2\pi\delta+u_0|$, with $R^2=u_1^2+u_2^2$ and $u_i=\sqrt2\,\sigma_\varphi z_i$ in the isotropic case. For independent centered Gaussians $u_0\sim\mathcal N(0,\sigma_0^2)$ and $u_1,u_2\sim\mathcal N(0,\sigma_c^2)$ with $\eta=\sigma_0^2/\sigma_c^2$, the same two integrations yield

\begin{equation}
P_{\rm sum}(\Delta;\eta)=\frac{1}{\sqrt{1+\eta}}\exp\!\left(-\frac{\Delta^2}{2\sigma_c^2(1+\eta)}\right),
\label{eq:3}
\end{equation}

with $\Delta=2\pi\delta$ the phase detuning ($\sigma_c=\sqrt2\sigma_\varphi$ at $\eta=1$ for the isotropic design with white output noise). We checked Eq.~\eqref{eq:3} against four million direct samples at twenty values of $(\eta,\Delta)$, agreeing to within $6.3\times10^{-4}$ (SM). The peak, $P_{\rm sum}(0;\eta)=1/\sqrt{1+\eta}$, is therefore fixed by $\eta$.

Equation~\eqref{eq:3} assumes uncorrelated coupling components of equal variance. Equation (S8) in the SM allows an arbitrary covariance for this pair.

The variance ratio $\eta$ depends on the estimator. The linearized Cayley projection uses the Frobenius metric and ignores the input covariance. For emittances $\epsilon_x,\epsilon_y$ and
per-plane noise traces $A_x,A_y$ one has exactly
$\eta_{\rm proj}-1=(A_x-A_y)(\epsilon_y-\epsilon_x)/(A_x\epsilon_x+A_y\epsilon_y)$: a flat beam alone,
a Twiss mismatch alone, or asymmetric beam position monitor (BPM) noise alone all leave $\eta=1$.

A constrained least-squares fit on $\mathrm{Sp}(4,\mathbb R)$ weights the tangent directions by the beam covariance. For flat beams
$\eta_{\rm grp}=(\epsilon_x+\epsilon_y)^2/(4\epsilon_x\epsilon_y)$ and
$P_{\rm grp}(0)=1/\sqrt{1+\eta_{\rm grp}}$, with
$\sigma_0^2=\sigma^2(1/\epsilon_x+1/\epsilon_y)/(2n)$ and $\sigma_c^2=2\sigma^2/[n(\epsilon_x+\epsilon_y)]$
(SM). We compared the two fits at five emittance ratios with $n=6400$ [Fig.~\ref{fig:main}(b)]. At $\epsilon_y/\epsilon_x=0.01$, unweighted projection gives $\eta=0.99$ and $P=0.740$. The Fisher fit gives $\eta=25.6$ and $P=0.153\pm0.029$, compared with predictions of $25.5$ and $0.194$.

At $100{:}1$, unweighted projection retains only $1/\eta_{\rm grp}\simeq3.9\%$ of the local Fisher information about coupling. Let $q=c/v$ denote the imposed coupling in units of the detuning-error standard deviation. At a matched false-alarm rate $\alpha=0.194$, we compare the predicted power of the Fisher spectral test with that of matched shrinkage and with the known-direction Neyman--Pearson bound for the full unweighted-projection tangent vector [Fig.~\ref{fig:main}(c)]. At $q=1$ the values are $0.683$, $0.238$, and $0.555$, respectively. At $q=2.5$ they are $0.986$, $0.402$, and $0.949$. The Fisher test exceeds the projected-data bound at both signals (SM, Sec.~S2.2).

Nothing in this construction is specific to accelerators: a counter-rotating 4D Froeschl\'e-type map reproduces the $1/\sqrt2$ peak for $n=256$--$4096$ and the detuning profile at $n=1024$ (SM-6). In the joint limit $r_0\to0$ with $r_0\propto n^{-1/6}$, nonlinear sampling shifts the peak to $-\delta_*$ while its height tends to $1/\sqrt2$. At the nominal resonance, $P(0)\simeq2^{-1/2}\exp[-b^2nr_0^6/(4\sigma^2\sin^4\theta)]$, where $b$ is the quartic coupling and $\theta=2\pi\nu$.

\section{Validation}

Figure~\ref{fig:main} and the End Matter compare the predicted profiles with simulations. As $n$ increases from 400 to 25\,600, the sum-resonance peak ranges from $0.7015$ to $0.7098$ (prediction $0.7071$, binomial standard error $0.0072$). The half-integer peak is $0.7095$ and the width ratio is $0.6946$. At five target probabilities the mean absolute deviation is $0.0056$ and the largest is $0.0083$. Inverting Eq.~\eqref{eq:1} gives
$\delta^\ast(P^\ast)=(\sigma_\varphi/\pi)\sqrt{2\ln[1/(\sqrt2\,P^\ast)]}$ for $0<P^\ast\le1/\sqrt2$. A uniformly distributed direction of the three-component error vector and no probability mass at the origin suffice for the $1/\sqrt2$ peak. Isotropic Gaussian errors give the full profile. Under the fixed-design central limit conditions in the SM, the same profile holds asymptotically for non-Gaussian noise. For Gaussian noise with the design held fixed, the measured
peak stays within $1.8$ standard deviations of $1/\sqrt2$ for $n=50$--$3200$. As $n\to\infty$ a limiting error density that is positive in a neighborhood of the origin keeps $P_{\rm cone}(0)$ positive;
a positive-definite covariance alone does not guarantee it (SM).

How does regularization affect the two kinds of error? The algebra splits, $\mathfrak{sp}(4)=\mathfrak{k}\oplus\mathfrak{p}$: the
detuning generator lies in the compact part $\mathfrak{k}$ and leaves $\|M\|_F$ invariant, while the
two coupling generators lie in the non-compact part $\mathfrak{p}$ and raise it. Among the three resonant directions, the map penalty $\lambda\|M\|_F^2$ shrinks only the two couplings, by a factor $1/(1+\kappa)$ with $\kappa=2\lambda/(nr_0^2)$. The predicted false-alarm rate $[1+(1+\kappa)^2]^{-1/2}$ falls from $0.71$ to $0.20$ as $\kappa$ increases from 0 to 4. At a signal-to-noise ratio of $2.5$, the measured fraction of missed instabilities rises from $5\%$ to $61\%$. A ridge penalty on the algebra leaves the peak at $1/\sqrt2$ (SM).

\begin{figure}[t]\centering
\includegraphics[width=0.94\columnwidth]{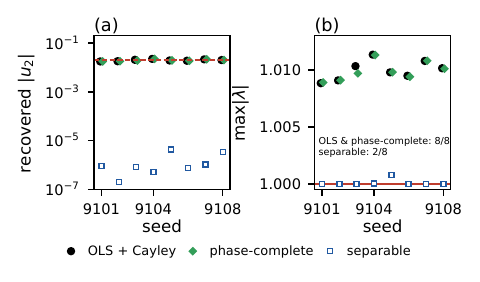}
\caption{Network blindness and its recovery. (a) Recovered $|u_2|$ for seeds 9101--9108: the linear estimator (OLS+Cayley) and the phase-complete network recover about $2\times10^{-2}$; the separable network stays near $10^{-6}$. (b) Spectral radius $\max|\lambda|$: the linear estimator and the phase-complete network flag all eight seeds; the separable network flags two of eight (seeds 9104 and 9105). Instability is $\max|\lambda|>1+10^{-12}$; the eight seeds have independent training noise.}\label{fig:blindness}\end{figure}

Symplectic network architectures introduce an analogous blind spot. In the resonant part $S_{\rm res}=\sum_{k=0}^2 u_k E_k$ of the perturbation, the coupling component $u_2$ multiplies the time-reversal-odd matrix $E_2$ ($\mathcal TE_2\mathcal T^{-1}=-E_2$; SM, Sec.~S3). At the sum resonance, any time-reversible separable model with even kinetic energy has $u_2=0$ to all orders, while in the shallow separable network tested here $u_2$ enters only at second order. Trained on a map with true coupling $0.02$ along $E_2$, this shallow network recovers a median $|u_2|=0.9\times10^{-6}$ and flags instability in two of eight runs, whereas the linear estimator flags all eight [Fig.~\ref{fig:blindness}].

 Rotating the same coupling to $E_1$ raises detection to eight of eight runs. For the original $E_2$ coupling, adding one phase-complete layer restores detection in all eight runs on the same data. On the transplanted HALF optics, a skew quadrupole at $\psi_x+\psi_y=\pi/2$ ($k_s=2\times10^{-3}$, $\rho=1.0010$) induces instability detected in all four linear fits and one of four network fits. The tested LA-SympNets \cite{Jin2020SympNets} ($L=2,3$, independent weights) and the converged eight-module G-SympNet recover the missing quadrature. Errors can then sample the full three-dimensional cone, with $1/\sqrt2$ as the isotropic benchmark (SM, Sec.~S3).

At resonance, restoring $u_2$ with $u_0$ and $u_1$ fixed increases the flag probability by $\Pr\{u_1^2\le u_0^2<u_1^2+u_2^2\}$. For isotropic errors at a stable resonance this increases the false-alarm probability by $1/\sqrt2-1/2\simeq0.21$. For an unstable map these additional flags are detections. Refitting can also change the other two components.

The same criterion gives a sum rule for a detuning scan. For each error realization, the unstable interval is centered at $-u_0/(2\pi)$ and has length $R/\pi$, where $R^2=u_1^2+u_2^2$. For a fixed error distribution, $\int P_{\rm cone}(\delta)\,d\delta=\mathbb E[R]/\pi$. For isotropic Gaussian errors the mean interval length is $\sigma_\varphi/\sqrt\pi$ (SM, Sec.~S1.5).

\section{A real lattice}

To test the reduction on realistic optics, we construct the element-by-element one-turn map of the HALF twenty-period 6BA ring (End Matter).

At the native working point, $\nu_x-\nu_y=31$. The two modes have the same Krein signature, so the difference resonance is stable under sufficiently small symplectic perturbations. In a scan that scales all quadrupole gradients uniformly, the tune sum stays at least $0.2$ from any integer. To probe the sum resonance we replace the linear rotation and retain the lattice sextupoles, $M_\delta=R_\delta R_{\rm true}^{-1}M_{\rm real}$ (nonlinear form $F_\delta=R_\delta R_{\rm true}^{-1}\circ F_{\rm real}$). At the transplanted working point $(0.30,0.70)$, with the sextupoles off, 200 estimates give $P(0)=0.705\pm0.032$. At $10^{-4}$ m with the sextupoles on, the observed displacement is consistent with the fitted detuning bias $-\mu_{u_0}/(2\pi)$. With the sextupoles off, seventeen detunings of the
transplanted map give an observed area ratio of $1.003$ against the zero-parameter prediction, with an uncertainty of about 8\%. For a fixed distribution of the coupling errors, detuning errors can shift or reshape the profile without changing its integrated area.

\section{Discussion}

At the sum resonance, the sign of $u_1^2+u_2^2-u_0^2$ depends only on the direction of the error. For isotropic errors, Eq.~\eqref{eq:1} thus gives a limiting false-alarm probability of $1/\sqrt2$ even as the fit converges to the stable map. Related statistics of Krein collisions arise in the dynamical instability of vortices coupled to phonon modes \cite{ArayaDay2026Vortex}.

Moving the working point away from resonance reduces the probability of a false alarm at $h=0$. For a $100{:}1$ beam, the Fisher fit lowers the predicted peak from $0.707$ to $0.194$. At a fixed threshold $h>0$, increasing the sample size also suppresses false alarms.

Equal damping $\gamma$ imposes a growth threshold, giving $P(0)\simeq 2^{-1/2}\exp[-(\gamma/\sigma_\varphi)^2]$ in the local model. Taking the noise to zero first gives zero risk, whereas removing damping first gives $1/\sqrt2$. Unequal damping gives $P(0)\simeq e^{-\gamma_x\gamma_y/\sigma_\varphi^2}/\sqrt{1+\eta_d}$, where $\eta_d=4\gamma_x\gamma_y/(\gamma_x+\gamma_y)^2$. Damping just one plane drives this probability to unity in the local model, a statistical signature of dissipation-induced destabilization (a Whitney umbrella boundary; SM) \cite{Kirillov2010WhitneyUmbrella}. At $h=\sigma_\varphi$, the probability is $0.0985$ for $(\gamma_x,\gamma_y)=(\sigma_\varphi,0)$ and $0.2601$ without damping (SM).

For flat beams with white output noise, unweighted projection fixes $\eta=1$ and loses the gain in coupling precision that the Fisher fit obtains from the beam covariance.

\begin{figure}[t]\centering
\includegraphics[width=0.94\columnwidth]{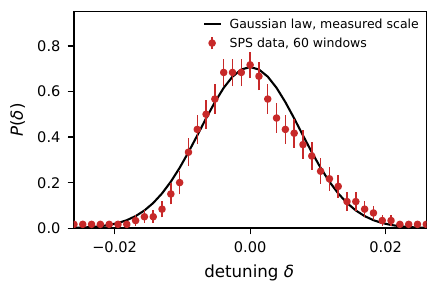}
\caption{Counterfactual detuning scan using 60 off-resonance CERN SPS windows. Red points give the fraction satisfying $|u_0+2\pi\delta|<\|u_c\|$, with $u_c=(u_1,u_2)$. The 41-point scan peaks at $\delta=0$ ($43/60$). The black curve is Eq.~\eqref{eq:1} with $\sigma_\varphi=0.02331$ estimated from all windows. Binomial bars are descriptive. Windows within each half share a reference, the same windows enter every detuning, and the error scale varies along the record (SM, Sec.~S4.5).}\label{fig:sps}\end{figure}

\textbf{CERN SPS data.} At the native off-resonance SPS working~point \cite{Bartosik2024SPS,Bartosik2024SPSdata}, the normalized one-step residual variances differ by a factor of $9.5$ between planes. Across 60 windows, the detuning-error variance exceeds the average of the two coupling variances by only $3\%$ ($\eta=1.03$). We estimated the errors from 3000 turns recorded by two BPM pairs near quadrature, using the opposite half of the record as the reference for each window. Projecting these errors onto the sum resonance gives $P(0)=43/60=0.717$ on the 41-point scan (Fig.~\ref{fig:sps}). The 51-point scan gives an area ratio of $0.96$ (SM, Sec.~S4.4).

At the sum resonance, the conditional mean growth rate of a spurious instability decays as $n^{-1/2}$ in the isotropic model, while the probability of predicting one tends to $1/\sqrt2$. Evaluating a symplectic surrogate near resonance therefore requires both its false-alarm rate and its sensitivity to genuine coupling [Fig.~\ref{fig:main}(c)].

\section*{Acknowledgments}
This work was supported by the National Key R\&D Program of China under Grant No.~2022YFA1602201, the Anhui Provincial Natural Science Foundation under Grant No.~2608085J007, and the National Natural Science Foundation of China under Grant No.~12675197. We thank the Hefei Comprehensive
National Science Center for their strong support on the STCF key technology research project, and the
Supercomputing Center of USTC for high-performance AI infrastructure services. We thank the CERN SPS
team for making the turn-by-turn dataset publicly available, and the HALF accelerator physics team at the National
Synchrotron Radiation Laboratory for the lattice model.

\section*{AI Use Disclosure}

The author formulated the physical model, derived the analytical results, and designed the numerical experiments. DeepSeek-V4.1-Flash assisted with code development and numerical simulations, while Gemini 4 Neon and ChatGPT (GPT-6.3 Astra) assisted with analytical and numerical cross-checks and English editing. The author verified the final manuscript and accompanying code and takes full responsibility for the work.

\section*{Data Availability Statement}
The data supporting the findings of this study are available within the paper and its Supplemental
Material. The archival CERN SPS turn-by-turn dataset is publicly available at
\url{https://doi.org/10.5281/zenodo.8278600}. Verification scripts, selected simulation outputs, fixed-point Jacobians for Fig. 2, and the 60-window SPS
summary are archived in Ref.~\cite{Luo2026KreinCode}. Inquiries regarding the HALF lattice file may be directed to the HALF accelerator physics team \cite{Bai2026PhotonScience}.

\bibliography{refs}

\section*{End Matter}

\subsection*{The HALF lattice}

We built the one-turn map element by element from the skew-free HALF lattice file supplied by the HALF team \cite{Bai2026PhotonScience}. The twenty-period 6BA lattice has a circumference of $479.860$ m, a total absolute bending angle of $438.567^\circ$ (net $360^\circ$, design total $438.6^\circ$), and 120 chromatic sextupoles with integrated strengths between $-34.9$ and $+40.1$ m$^{-2}$. We retained edge focusing on both sides of every dipole. The resulting four-dimensional map has
$\det M=1$ and a symplectic residual of $4.0\times10^{-15}$, all four eigenvalues on the unit circle,
and fractional tunes $(0.2100,0.2100)$, matching the design values $\nu_x=48.210$, $\nu_y=17.210$; the map is computed in the lattice-file coordinates and Courant--Snyder normalized at the native working point, where its Jacobian at the fixed point is $R_{\rm true}=DF_{\rm real}(0)$, the rotation used in the transplant. Tracking through every element for 400 turns (zero initial momenta, $x$-$y$ launch at 40 angles, escape at 30 mm) gives a dynamic
aperture of 8--10 mm with the sextupoles on and 20--30 mm with them off.
\subsection*{Validation details}

\textbf{Shape.} With $n=1600$ and $\sigma/r_0=0.10$, we measured $P(\delta)$ on a grid spanning
$\delta/\sigma_\varphi\in[0,0.56]$ with 3000 estimates per point. The per-estimate unstable-band half-width has measured median $0.2631\,\sigma_\varphi$ (predicted $0.2650\,\sigma_\varphi$) and mean $0.2829\,\sigma_\varphi$ (predicted $0.2821\,\sigma_\varphi$).

\textbf{The peak.} $P_{\rm sum}(0)$ was measured for $n=400$, 1600, 6400 and 25600: $0.7098$, $0.7030$, $0.7015$ and $0.7035$, all within the statistical error of $0.0072$. \textbf{Half-integer line.} On the half-integer line, with $n=6400$, the peak is $0.7095$ and the width ratio to
the sum line is $0.6946$ against the predicted $0.7071$.

\textbf{Inverse.} At five targets $P^\ast=0.5, 0.3, 0.2, 0.1, 0.05$, the parameter-free $\delta^\ast$ gives $0.492$, $0.295$, $0.208$, $0.104$, $0.048$ (mean absolute deviation $0.0056$, maximum $0.0083$, 6000 trials per target).

\end{document}